\documentclass[conference]{IEEEtran}
\IEEEoverridecommandlockouts
\usepackage{cite}
\usepackage{amsmath,amssymb,amsfonts}
\usepackage{graphicx}
\graphicspath{{images/}}
\usepackage{textcomp}
\usepackage{xcolor}
\usepackage{hyperref}
\usepackage{tabularx}

\usepackage[most, theorems]{tcolorbox}
\usepackage{multirow}
\usepackage{booktabs}
\usepackage{tikz}
\usetikzlibrary{arrows.meta,positioning,fit,backgrounds,shapes.geometric}

\def\BibTeX{{\rm B\kern-.05em{\sc i\kern-.025em b}\kern-.08em
    T\kern-.1667em\lower.7ex\hbox{E}\kern-.125emX}}

\usepackage{listings}
\usepackage{booktabs}
\usepackage{microtype}

\definecolor{primaryDark}{RGB}{30, 41, 59}      
\definecolor{accentColor}{RGB}{14, 116, 144}    
\definecolor{codeBg}{RGB}{248, 250, 252}        
\definecolor{codeFrame}{RGB}{226, 232, 240}     
\definecolor{codeComment}{RGB}{100, 116, 139}   
\definecolor{codeKeyword}{RGB}{194, 65, 12}     
\definecolor{codeString}{RGB}{15, 118, 110}     
\definecolor{codeInlineBg}{RGB}{241, 245, 249}  

\lstdefinestyle{bashStyle}{
    language=bash,
    backgroundcolor=\color{codeBg},
    basicstyle=\footnotesize\ttfamily\color{primaryDark},
    keywordstyle=\bfseries\color{codeKeyword},
    stringstyle=\color{codeString},
    commentstyle=\itshape\color{codeComment},
    numberstyle=\tiny\color{codeComment},
    showstringspaces=false,
    breaklines=true,
    breakatwhitespace=true,
    frame=single,
    framesep=5pt,
    xleftmargin=1pt,
    framexleftmargin=1pt,
    tabsize=2,
    captionpos=b
}

\usepackage{eso-pic}
\AddToShipoutPictureBG*{\AtPageUpperLeft{\put(\LenToUnit{0.5\paperwidth},\LenToUnit{-0.45in}){\makebox(0,0)[ct]{\small Demo Paper (NOMS 2027)}}}}

\begin{document}

\title{From Natural-Language Questions to Auditable Packet Evidence with an Agentic LLM\\
\thanks{This publication has been funded by MICIN/AEI/10.13039/501100011033 under grant PID2024-161902OB-I00 and from the project NetSEA-GPT (C-ING-300-UGR23).}
}

\author{\IEEEauthorblockN{ Carlota de~la~Vega-Soriano, Irene Gosálvez-White, Roberto Magán-Carrión and Pedro García-Teodoro}
\IEEEauthorblockA{\textit{Network Engineering \& Security Group - CITIC} \\
\textit{School of Computer Science and Telecommunication Engineering} \\
University of Granada\\
Granada, Spain \\
\{carlotadelavega,irenegwh,rmagan,pgteodor\}@ugr.es}
}

\maketitle

\begin{abstract}
Interpreting packet captures involves manually selecting protocol views, inspecting fields, and correlating packets, a process that becomes increasingly impractical as alert volumes grow. We present an on-premises agentic pipeline that translates natural-language analysis intents into answers grounded in auditable packet-level evidence. An analyst submits a query through a chat interface, where an agent orchestrator directs a locally hosted LLM to invoke Model Context Protocol (MCP) tools and follow a skill that specifies how to locate the capture and select relevant views. The tools apply predefined, protocol-specific Wireshark display filters, preventing the model from generating filters or accessing raw packet bytes, while the server logs every tool invocation independently of the model’s text. In an evaluation comprising five questions about an Nmap scan capture, the model chose the expected views every time and answered three correctly, one partly, and one incorrectly, with errors consistent with faulty reasoning rather than faulty filtering.
\end{abstract}

\begin{IEEEkeywords}
Network security; SOC automation; Large language models; LLM agents; Model Context Protocol; Packet analysis
\end{IEEEkeywords}

\section{Introduction}
Packet-level network traffic captures provide a rich source of evidence for understanding network communications. They underpin network monitoring, troubleshooting, and security incident investigations, yet extracting meaningful insights requires selecting appropriate protocol views, interpreting fields, and correlating packets across layers. This manual analysis is difficult to scale across large alert volumes, particularly in network operations centres (NOCs) and, more critically, security operations centres (SOCs), where skilled analysts are often in short supply.

Large language models (LLMs) are an attractive assistant for this task, and recent work examines their role in network engineering and operations~\cite{fricke,nakamura}. Their usefulness depends on what goes into the prompt, since dumping a raw capture into the context window is expensive and unreliable. In our preliminary evaluation of LLMs answering questions about network traces~\cite{gosalvez}, filtering the traffic to the protocol mentioned in the question reduces the prompt length by roughly 58-64\% on average and generally improves answer quality. This raises the question of who selects the filters, and letting the model choose among a set of tools leads naturally to an agentic design. However, giving an agent access to security data raises concerns about what the model can see and how operators can audit the evidence behind its conclusions. Copilots such as TACO~\cite{taco} answer natural-language questions about captures; we let the analyst express an analysis intent in the same way and focus on making the evidence behind each answer verifiable.

This demo presents an executable system that translates natural-language queries submitted through a chat interface into answers supported by auditable evidence. Its main contributions are as follows:

\begin{itemize}
    \item \textbf{Intent-based traffic analysis:} The analyst states an analysis intent in natural language, and the platform decides which capture and protocol view to consult and answers from the evidence, through an on-premises pipeline (see Section~\ref{sec:arch}).
    \item \textbf{Separation of capability and procedure:} The orchestrator exposes system capabilities through Model Context Protocol (MCP) tools and defines operational procedures through skills, allowing either component to be modified independently without requiring changes to the other (Section~\ref{sec:toolsskills}).
    \item \textbf{Auditable static network protocol filters:} The model reads captures only through MCP tools that apply fixed, protocol-specific display filters, and the server logs every call, so the evidence behind an answer can be verified independently of what the model answers (Section~\ref{sec:filters}).
\end{itemize}

\begin{figure}[t]
\centering
\resizebox{\columnwidth}{!}{%
\begin{tikzpicture}[
  font=\sffamily\footnotesize,
  box/.style={draw, rounded corners=2pt, minimum height=0.85cm, minimum width=3.3cm, align=center, fill=white, line width=0.5pt},
  store/.style={draw, cylinder, shape border rotate=90, aspect=0.25, minimum height=0.85cm, minimum width=2.9cm, align=center, fill=white, line width=0.5pt},
  arr/.style={-{Stealth[length=2.2mm]}, line width=0.6pt},
  num/.style={circle, fill=black, text=white, inner sep=1pt, font=\sffamily\bfseries\scriptsize, minimum size=3.7mm},
  grp/.style={draw, dashed, rounded corners=3pt, inner sep=6pt, line width=0.5pt},
  plat/.style={draw, rounded corners=4pt, inner sep=8pt, line width=0.6pt, fill=black!5}
]
\node[box] (ui) {Open WebUI};
\node[box, right=1.1cm of ui] (skills) {Skills};
\node[box, below=0.9cm of ui] (proxy) {OpenAI-compatible\\proxy (\texttt{/v1})};
\node[box, below=0.9cm of skills] (hermes) {Hermes Agent\\orchestrator};
\node[box, below=0.9cm of proxy] (mcp) {MCP server\\(\texttt{/mcp}, FastMCP)};
\node[box, below=0.9cm of hermes] (llm) {Local LLM server\\(Ollama)};
\node[box, below=0.9cm of mcp] (views) {Protocol views\\(MCP tools)};
\node[store, below=0.9cm of llm] (lake) {Datalake\\catalog + PCAPs};
\node[grp, fit=(proxy)(mcp), label={[font=\sffamily\scriptsize, anchor=south west]north west:backend}] (be) {};
\node[anchor=south west, font=\sffamily\scriptsize\bfseries] (ttl) at ([yshift=0.25cm]ui.north west) {Demo platform (Docker Compose, single host)};
\begin{scope}[on background layer]
\node[plat, fit=(ttl)(ui)(skills)(proxy)(hermes)(mcp)(llm)(views)(lake)(be)] (platform) {};
\end{scope}
\draw[arr] (ui) -- node[num, pos=0.5] {1} (proxy);
\draw[arr] (proxy) -- node[num, pos=0.5] {2} (hermes);
\draw[arr] (hermes) -- node[num, pos=0.5] {3} (llm);
\draw[arr] (hermes) -- node[num, pos=0.5] {4} (skills);
\draw[arr] ([yshift=-0.25cm]hermes.west) -- ++(-0.55,0) |- node[num, pos=0.78] {5} (mcp.east);
\draw[arr] (mcp) -- node[num, pos=0.5] {6} (views);
\draw[arr] (views) -- node[num, pos=0.5] {7} (lake);
\end{tikzpicture}}
\caption{Architecture and step-by-step  workflow of the demo platform.}
\label{fig:arch}
\end{figure}
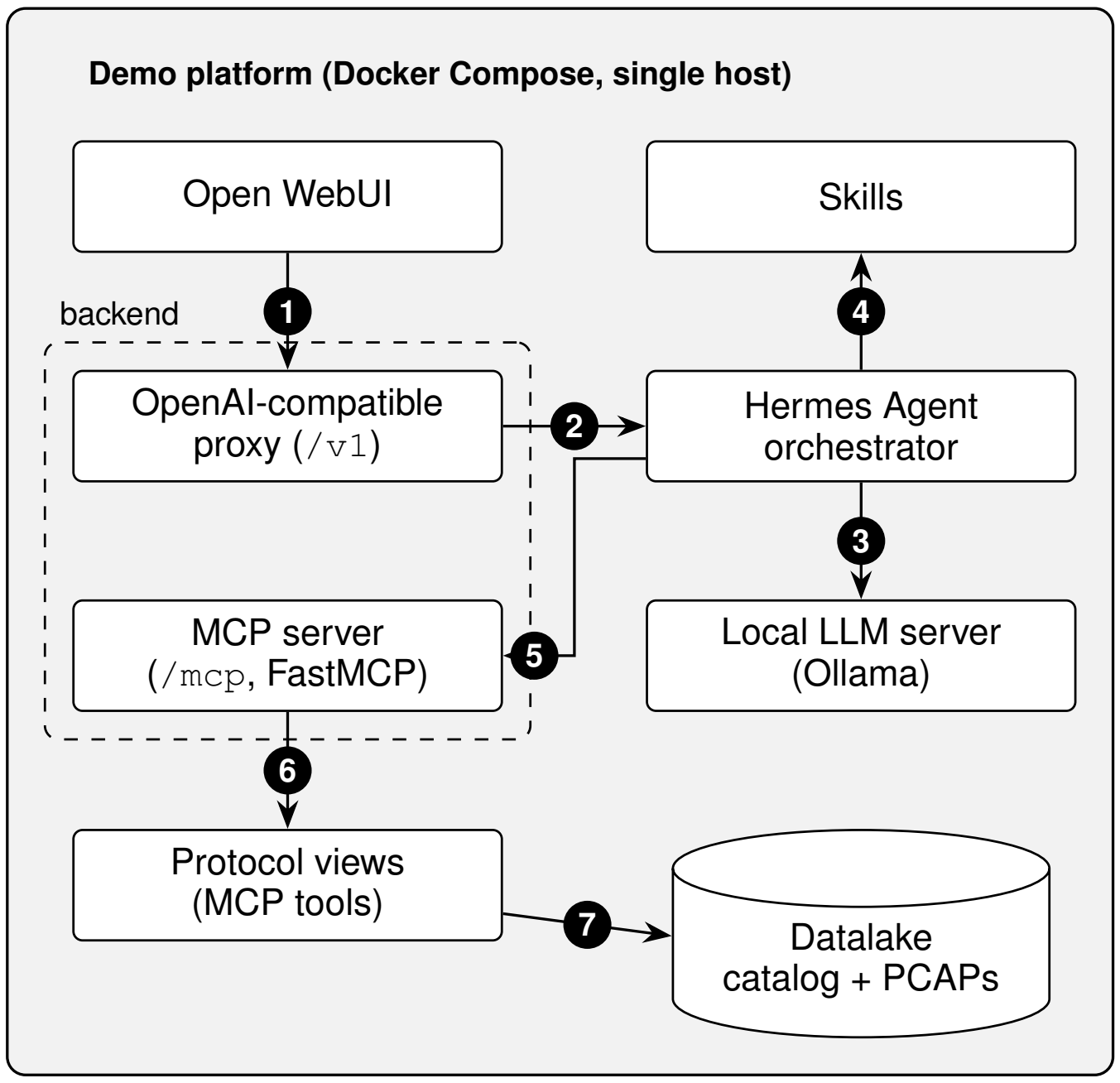

\section{System Architecture}\label{sec:arch}
Figure~\ref{fig:arch} illustrates the architecture of the demo platform.
 
\subsection{Frontend and API Gateway}\label{sec:gateway}
Analysts interact with the demo through Open WebUI~\cite{openwebui}, a chat frontend (Fig.~\ref{fig:arch}, step 1). Each request first reaches an \emph{OpenAI-compatible proxy}, a FastAPI service that relays it to Hermes Agent~\cite{hermes}, the orchestrator that drives the LLM (Fig.~\ref{fig:arch}, step 2; see Section~\ref{sec:orch}). Before relaying a request, the proxy replaces capture attachments with short references to files in a staging area, so the model never sees raw packet bytes or filesystem paths, and it prepends a scope prompt that limits the assistant to defensive cybersecurity and marks content from captures and tool outputs as untrusted data.

\subsection{Orchestrator and Model}\label{sec:orch}
Hermes Agent orchestrates interactions between the LLM and the tools available to it. For each question it first sends the model the available tools and skills (see Fig.~\ref{fig:arch}, step 3) and then relays the model's tool calls and their results until the model produces a final answer (see Fig.~\ref{fig:seq}). Since the LLM is hosted locally, neither analyst queries nor packet captures leave the premises. Moreover, the pipeline is model-agnostic, allowing the underlying LLM to be replaced without requiring modifications.

\subsection{Tools and Skills}
\label{sec:toolsskills}
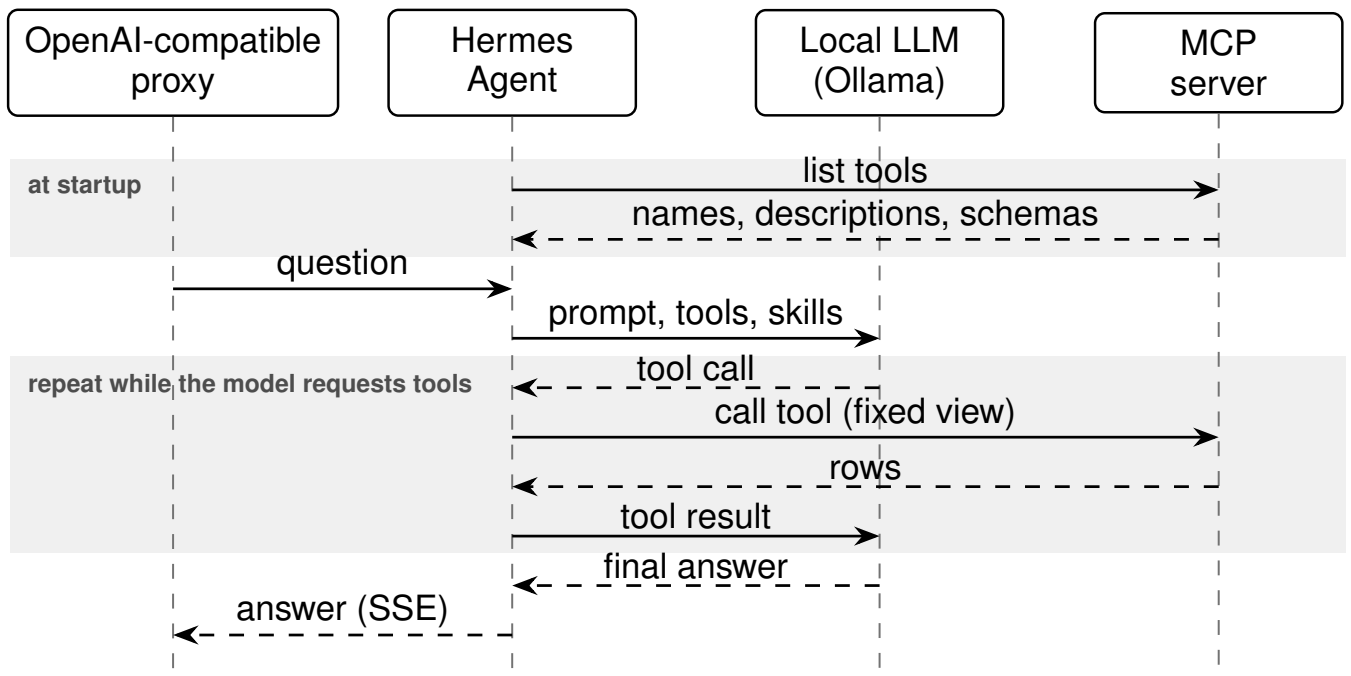
\begin{figure}[t]
\centering
\resizebox{\columnwidth}{!}{%
\begin{tikzpicture}[
  font=\sffamily\scriptsize,
  lane/.style={draw, rounded corners=2pt, minimum height=0.62cm, minimum width=1.75cm, align=center, fill=white, line width=0.5pt},
  life/.style={dashed, line width=0.4pt, black!55},
  msg/.style={-{Stealth[length=1.8mm]}, line width=0.55pt},
  ret/.style={-{Stealth[length=1.8mm]}, line width=0.55pt, dashed},
  lbl/.style={font=\sffamily\scriptsize, inner sep=1.2pt, above}
]
\pgfmathsetmacro{\dy}{0.35}
\newcommand{\Y}[1]{(-0.9-#1*\dy)}
\node[lane] (p) at (0,0) {OpenAI-compatible\\proxy};
\node[lane] (h) at (2.4,0) {Hermes\\Agent};
\node[lane] (l) at (5.0,0) {Local LLM\\(Ollama)};
\node[lane] (m) at (7.4,0) {MCP\\server};
\foreach \n in {p,h,l,m}{\draw[life] (\n.south) -- ++(0,-4.0);}
\begin{scope}[on background layer]
\fill[black!6] (-1.15,{-0.9-0*\dy+0.22}) rectangle (8.3,{-0.9-1*\dy-0.12});
\fill[black!6] (-1.15,{-0.9-4*\dy+0.22}) rectangle (8.3,{-0.9-7*\dy-0.12});
\end{scope}
\node[anchor=north west, font=\sffamily\bfseries\tiny, text=black!70] at (-1.15,{-0.9-0*\dy+0.22}) {at startup};
\node[anchor=north west, font=\sffamily\bfseries\tiny, text=black!70] at (-1.15,{-0.9-4*\dy+0.22}) {repeat while the model requests tools};
 
\draw[msg] (2.4,{-0.9-0*\dy}) -- node[lbl] {list tools} (7.4,{-0.9-0*\dy});
\draw[ret] (7.4,{-0.9-1*\dy}) -- node[lbl] {names, descriptions, schemas} (2.4,{-0.9-1*\dy});
\draw[msg] (0,{-0.9-2*\dy}) -- node[lbl] {question} (2.4,{-0.9-2*\dy});
\draw[msg] (2.4,{-0.9-3*\dy}) -- node[lbl] {prompt, tools, skills} (5.0,{-0.9-3*\dy});
\draw[ret] (5.0,{-0.9-4*\dy}) -- node[lbl] {tool call} (2.4,{-0.9-4*\dy});
\draw[msg] (2.4,{-0.9-5*\dy}) -- node[lbl] {call tool (fixed view)} (7.4,{-0.9-5*\dy});
\draw[ret] (7.4,{-0.9-6*\dy}) -- node[lbl] {rows} (2.4,{-0.9-6*\dy});
\draw[msg] (2.4,{-0.9-7*\dy}) -- node[lbl] {tool result} (5.0,{-0.9-7*\dy});
\draw[ret] (5.0,{-0.9-8*\dy}) -- node[lbl] {final answer} (2.4,{-0.9-8*\dy});
\draw[ret] (2.4,{-0.9-9*\dy}) -- node[lbl] {answer (SSE)} (0,{-0.9-9*\dy});
\end{tikzpicture}}
\caption{Message flow for one question.}
\label{fig:seq}
\end{figure}

\emph{Tools} define what the model can do: they are functions the model can call to obtain data or perform actions, each announced with a name, a description, and typed parameters. They are served by an MCP~\cite{mcp} server hosted by the backend, and Hermes lists them at startup, includes their schemas in every request, and executes the model's calls (Fig.~\ref{fig:arch}, steps 3 and 5; and Fig.~\ref{fig:seq}). Besides tools to find stored captures and register uploaded ones, the server offers four \emph{view tools}, one per protocol (see Table~\ref{tab:views}), each of which applies a fixed Wireshark display filter to a capture and returns only a fixed set of header fields.
 
\emph{Skills} define how and when to do it: they are Markdown-based procedures that tell the model how to use the tools for a type of task. Unlike a tool, a skill shows the model only its name and description until the request matches; then its full text is loaded (Fig.~\ref{fig:arch}, step 4).

\begin{figure*}[t]
\centering
\begin{minipage}[c]{0.53\textwidth}
\centering
\begin{tcolorbox}[colback=white, colframe=black!40, boxrule=0.4pt, arc=1pt, left=2pt, right=2pt, top=2pt, bottom=2pt, boxsep=0pt]
\includegraphics[width=\linewidth]{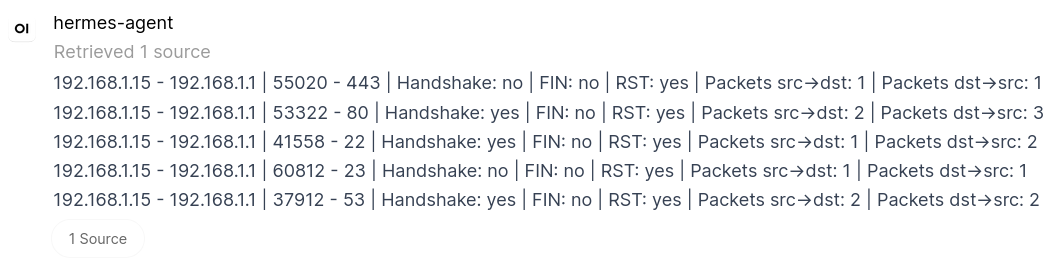}
\end{tcolorbox}
{\footnotesize (a)}
\end{minipage}\hfill
\begin{minipage}[c]{0.42\textwidth}
\centering
\begin{tcolorbox}[colback=black!5, colframe=black!40, boxrule=0.4pt, arc=1pt, left=3pt, right=3pt, top=2.5pt, bottom=2.5pt]
\ttfamily\fontsize{5.8}{6.8}\selectfont\raggedright
PCAP\_VIEW\_APPLIED \{\\
\hspace*{1em}"capture\_id": "5aeef87f-4080-41fd-b231-1685e1a5b883",\\
\hspace*{1em}"tool": "pcap\_ip", "display\_filter": "ip",\\
\hspace*{1em}"offset": 0, "returned": 30, "matched": 30\}\\[0.4ex]
PCAP\_VIEW\_APPLIED \{\\
\hspace*{1em}"capture\_id": "5aeef87f-4080-41fd-b231-1685e1a5b883",\\
\hspace*{1em}"tool": "pcap\_tcp",\\
\hspace*{1em}"display\_filter": "tcp \&\& !icmp \&\& !icmpv6",\\
\hspace*{1em}"offset": 0, "returned": 16, "matched": 16\}
\end{tcolorbox}
{\footnotesize (b)}
\end{minipage}
\caption{Demo setup for Q5 (Table~\ref{tab:scen}): (a) answer in Open WebUI; (b) audit records of the two filters applied, as written in the backend log.}
\label{fig:setup}
\end{figure*}

\begin{table}[t]
\caption{Protocol views offered as MCP tools}
\label{tab:views}
\centering
\footnotesize
\setlength{\tabcolsep}{3pt}
\begin{tabular}{@{}lll@{}}
\toprule
Tool & Display filter & Main fields \\
\midrule
\texttt{pcap\_ip} & \texttt{ip} & addresses, protocol, TTL \\
\texttt{pcap\_arp} & \texttt{arp} & opcode, MACs, IPs \\
\texttt{pcap\_tcp} & \texttt{tcp \&\& !icmp \&\& !icmpv6} & ports, flags, seq/ack \\
\texttt{pcap\_udp} & \texttt{udp \&\& !icmp \&\& !icmpv6} & ports, length, checksum \\
\bottomrule
\end{tabular}
\end{table}
\subsection{Controlled Data Access and Audit}\label{sec:filters}

The datalake (Fig.~\ref{fig:arch}, step 7) stores the captures, and the model never accesses it directly. A view tool receives only a capture identifier and paging parameters; its Wireshark display filter~\cite{wireshark} and field set are fixed in code (see Table~\ref{tab:views}), so the model cannot supply a filter expression. This makes the evidence reproducible and rules out injection through filter strings. Each tool also launches \texttt{tshark} without a shell, bounds its output, and never returns file paths. Because the views return only fixed-format header fields (addresses, ports, flags), the content carried inside a packet never reaches the model, so an attacker cannot plant instructions for the model in the captured traffic. The sole exception is the original file name of an uploaded capture, which is exposed in the staging reference and governed exclusively by the scope prompt (see Section~\ref{sec:gateway}), which offers no guarantee.

Finally, every view call (Fig.~\ref{fig:arch}, step 6) emits a server-side audit record with the tool, the display filter, the paging, and the rows returned and matched, regardless of what the model writes (Fig.~\ref{fig:setup}).

\section{Demo Setup and Scenarios}\label{sec:impl}
The practical demo runs on a single NVIDIA DGX Spark (GB10, 128 GB of unified memory) deployed with Docker Compose. On top of it, a Python 3.12 backend built with FastAPI and the MCP SDK reads captures through \texttt{tshark}, while a PostgreSQL catalog (identifier, file location, time window) and the PCAP files on disk make up the datalake. Qwen 2.5 72B, served locally through Ollama~\cite{ollama} with a 32K-token context window, acts as the LLM, since it was the most accurate of the models compared in a preliminary study~\cite{gosalvez}. Finally, the \emph{pcap-filter} skill tells the model how to resolve the target capture, pick the fewest views, and answer only from the returned rows.
 
A user can either attach a capture to the chat, which is the flow used in the demo, or refer to one already stored in the datalake by identifier, time window, or ``the latest capture''. In the live demo, the presenter attaches the capture and asks Q1 to Q5 in the chat; the audience sees the answer in one window (Fig.~\ref{fig:setup}a) and the \texttt{PCAP\_VIEW\_APPLIED} records in a terminal (Fig.~\ref{fig:setup}b), and can check that the filter applied matches the expected view. The code, deployment files, skills, captures, and questions are in the public repository~\cite{repo}.

\begin{table}[!b]
\caption{Demo questions and results}
\label{tab:scen}
\centering
\footnotesize
\setlength{\tabcolsep}{3pt}
\begin{tabular}{@{}lllll@{}}
\toprule
ID & Question & Expected view(s) & View(s) correct & Answer correct \\
\midrule
Q1 & IPv4 addresses & \texttt{pcap\_ip} & Yes & Yes \\
Q2 & ARP flows & \texttt{pcap\_arp} & Yes & Yes \\
Q3 & TCP resets & \texttt{pcap\_tcp} & Yes & No \\
Q4 & IP-UDP ports & \texttt{pcap\_ip}, \texttt{pcap\_udp} & Yes & Yes \\
Q5 & TCP sessions & \texttt{pcap\_ip}, \texttt{pcap\_tcp} & Yes & Partly \\
\bottomrule
\end{tabular}
\end{table}

 Next, we study two scenarios, both using a single capture of an Nmap scan of ports 22, 23, 53, 80, and 443; each question took 55-162 s on the DGX Spark, with 3-4 LLM calls, 2-3 tool calls, and 19K-30K prompt tokens. No prompt exceeded the 32K window, so no truncation occurred.

\subsection{Scenario 1: single-view questions}
Scenario 1 has three single-view questions (see Table~\ref{tab:scen}): Q1 asks for the unique IPv4 addresses, Q2 for the ARP flows, and Q3 for the ports whose connection attempts were refused with a RST. The full questions and answers are in the repository~\cite{repo}. In all three the model calls the expected view, and Q1 and Q2 are answered correctly. In Q3, however, it lists all five scanned ports (22, 23, 53, 80, 443), whereas only 23 and 443 were refused; on the other three, the RST closes a connection that had already been established. The failure therefore concerns TCP semantics, not the filter.

\subsection{Scenario 2: multi-view questions}
Scenario 2 comprises two questions that each need two views: Q4 asks for the private source addresses and the UDP ports they contact, and Q5 for every TCP session per address pair, with its handshake, termination, and packets per direction (Fig.~\ref{fig:setup}a). Since each view exposes only its own protocol's fields, the model must call both and join their rows by frame number, which it did in both questions. Q4 is answered correctly. In Q5, handshake, FIN, and RST are right in all five sessions, but the packet counts are wrong in the three sessions with a completed handshake, where the capture has 3 client and 1 server packets, whereas the model reports 2 and 3, 1 and 2, and 2 and 2 (Fig.~\ref{fig:setup}a).

\section{Conclusion}
We presented an on-premises demo that answers natural-language questions about a packet capture and shows the evidence behind each answer. In five questions, the model chose the expected views every time and answered three correctly, one partly, and one incorrectly. Since no prompt was truncated, the rows returned by each view reached the model, so each failure points to its reasoning rather than to the filtering.

Despite these results, some limitations apply. Both errors (Q3 and Q5) are consistent with reasoning errors over protocol state rather than with filtering errors. Hermes requires a context window of at least 64K tokens and assumes it is available, whereas Qwen 2.5 72B has a native window of 32K tokens. Ollama silently truncates any longer prompt, so on larger captures, such as the real-traffic capture in the repository, answers would rest on partial evidence. The evaluation covers one model, one small capture, and a single run per question.

As future work, we plan to add retrieval-augmented generation (RAG) with protocol knowledge, such as the TCP state machine, to use a model with a native 64K context, to test prompt injection through file names, and to evaluate larger captures.

\bibliographystyle{IEEEtran}
\bibliography{references}

@inproceedings{fricke,
  author    = {Fricke, S. and Friesen, M. and Jasperneite, J.},
  title     = {{LLMs} for network engineering automation: {State} of the art and research directions},
  booktitle = {IEEE Netw. Oper. Manage. Symp. (NOMS)},
  year      = {2026},
  pages     = {1--6}
}

@inproceedings{nakamura,
  author    = {Nakamura, R. and Eguchi, K.},
  title     = {How helpful is {LLM} assistance in network operations? {A} case study at a large demonstration network},
  booktitle = {IEEE Netw. Oper. Manage. Symp. (NOMS)},
  year      = {2026},
  pages     = {1--10}
}

@misc{gosalvez,
  author       = {Gos{\'a}lvez-White, I. and Mag{\'a}n-Carri{\'o}n, R. and de la Vega-Soriano, C. and Garc{\'\i}a-Teodoro, P.},
  title        = {Do {LLMs} understand network traces? {A} comparative study of reasoning over raw and filtered traffic data},
  howpublished = {arXiv preprint arXiv:2611.22575},
  year         = {2026},
  note         = {Submitted to IEEE Netw. Oper. Manage. Symp. (NOMS)}
}

@inproceedings{taco,
  author    = {T{\'o}thfalusi, T. and Csisz{\'a}r, Z. and Varga, P.},
  title     = {{TACO}: {A} generative {AI} copilot for intent-based telecommunication core network analysis},
  booktitle = {IEEE Netw. Oper. Manage. Symp. (NOMS)},
  year      = {2025}
}

@misc{openwebui,
  title        = {{Open WebUI}},
  howpublished = {[Online]. Available at: \url{https://github.com/open-webui/open-webui}}
}

@misc{hermes,
  author       = {{Nous Research}},
  title        = {Hermes Agent},
  howpublished = {[Online]. Available at: \url{https://github.com/NousResearch/hermes-agent}}
}

@misc{mcp,
  title        = {Model Context Protocol specification},
  howpublished = {[Online]. Available at: \url{https://modelcontextprotocol.io}}
}

@misc{wireshark,
  author       = {{Wireshark Foundation}},
  title        = {Wireshark display filter reference},
  howpublished = {[Online]. Available at: \url{https://www.wireshark.org/docs/dfref/}}
}

@misc{ollama,
  title        = {{Ollama}},
  howpublished = {[Online]. Available at: \url{https://ollama.com}}
}

@misc{repo,
  author       = {{NESG Group}},
  title        = {Demo for {NOMS} 2027},
  howpublished = {GitHub repository. [Online]. Available at: \url{https://github.com/NESG-group/demo-noms-2027}}
}
 
\end{document}